\documentclass[conference,letterpaper]{IEEEtran}

\usepackage[T1]{fontenc}
\usepackage[utf8]{inputenc}
\usepackage{cite}
\usepackage{amsmath,amssymb}
\usepackage{graphicx}
\usepackage{booktabs}
\usepackage{array}
\usepackage{tabularx}
\usepackage{multirow}
\usepackage{xcolor}
\usepackage{url}
\usepackage{microtype}
\usepackage{enumitem}
\usepackage{mathtools}

\newif\ifblind
\blindfalse

\newcommand{\E}{\mathbb{E}}
\newcommand{\vect}[1]{\boldsymbol{#1}}
\newcolumntype{Y}{>{\raggedright\arraybackslash}X}

\IEEEoverridecommandlockouts

\begin{document}

\title{Adaptive Trustworthy AIoT Digital Twins for Climate-Resilient Railway Infrastructure: Architecture and Controlled Evaluation}

\author{
\IEEEauthorblockN{
Francesco Flammini\IEEEauthorrefmark{1}\IEEEauthorrefmark{2}%
\thanks{Corresponding author: F. Flammini
(francesco.flammini@unifi.it).},
Hangli Ge\IEEEauthorrefmark{3}
}
\IEEEauthorblockA{\footnotesize
\IEEEauthorrefmark{1}University of Applied Sciences and Arts of Southern Switzerland, Switzerland;
\IEEEauthorrefmark{2}University of Florence, Italy;
\IEEEauthorrefmark{3}University of Tokyo, Japan
}
}


\maketitle

\begin{abstract}
Climate-related extreme weather and environmental hazards increasingly threaten railway infrastructure, yet current monitoring systems struggle to reconcile heterogeneous, asynchronous, and uncertain evidence from mobile and trackside sensors, satellite Earth Observation (EO), and maintenance records. This paper presents a hierarchical Artificial Intelligence of Things (AIoT) digital-twin architecture spanning space-ground sensing and the edge-cloud continuum. Source-specific anomaly detectors operate near the data, while a corridor twin performs quality-aware Dynamic Bayesian Network (DBN) fusion and produces an auditable evidence record. A safety-constrained MAPE-K loop adapts sensing, feature uplink, inference placement, and alert escalation according to posterior risk, uncertainty, and source health. In a controlled generative benchmark with three degradation mechanisms, asynchronous EO, missing observations, and sensor drift, the adaptive twin achieves an area under the precision-recall curve of 0.807, an F1 score of 0.734, and a Brier score of 0.064, versus 0.614, 0.566, and 0.130 for static late fusion. It remains within 0.4\% of an always-high-rate DBN while reducing simulated uplink by 75.4\%; episode recall by critical onset is 93.4\% with a median lead of 10.3 days. These methodological, rather than field-performance, results indicate how interpretable fusion and self-adaptation can support climate-resilient railway safety monitoring.
\end{abstract}


\section{Introduction}
Railway infrastructure is a geographically extended cyber-physical system (CPS) whose condition is influenced by both asset degradation and environmental processes. Track irregularities, ballast deterioration, flooding, slope movement, subsidence, vegetation, and debris may evolve at different time scales and may become safety relevant before they are visible through a single monitoring channel. Mobile measurements acquired during train operation provide direct evidence of the dynamic response of the track, whereas satellite EO provides repeated context on ground motion, surface water, moisture, vegetation, and terrain. Trackside environmental sensing and maintenance records add further evidence. The resulting monitoring problem is therefore heterogeneous, asynchronous, partially observed, and resource constrained.

Artificial Intelligence of Things (AIoT) offers a suitable systems perspective because intelligence is distributed among sensing nodes, edge resources, cloud services, and operational users. However, a railway safety-monitoring architecture must address requirements that are often treated separately: event-time and geospatial alignment; model and data quality; low-latency local detection; scalable corridor-level reasoning; bandwidth-aware operation; interpretability; traceability; and human authority over maintenance actions. A digital twin can serve as the run-time state and knowledge model connecting these concerns, provided that it goes beyond visualisation and supports probabilistic prediction, adaptation, and evidence management~\cite{flammini2021dtruntime,ferdousi2022railtwin}.


The main novel contributions of this paper are:
\begin{enumerate}[leftmargin=*,nosep]
    \item a new hierarchical AIoT architecture integrating device, segment, and corridor twins across a space-ground and edge-cloud continuum;
    \item a quality-aware two-level fusion model in which source-specific anomaly evidence is integrated by an interpretable DBN with explicit uncertainty and provenance;
    \item a safety-constrained MAPE-K policy that adapts sampling, communication, computation placement, and alert escalation; and
    \item a new controlled quantitative evaluation, including ablations against single-source, static-fusion, non-adaptive, and always-high-rate baselines.
\end{enumerate}
The intended application is advisory safety monitoring: the system ranks and explains evidence for inspection and maintenance planning, rather than autonomously authorising railway operations.

\section{Related Work and Research Gap}
AI applications in railways cover inspection, maintenance, traffic management, safety, autonomy, and passenger services, but uncertainty management and integration into operational decision processes remain recurring challenges~\cite{tang2022railai}. Existing railway digital-twin work provides useful abstractions for asset insight, foresight, and oversight~\cite{ferdousi2022railtwin}. In parallel, satellite SAR interferometry and multispectral sensing support large-area deformation and environmental monitoring~\cite{torres2012sentinel1,drusch2012sentinel2,crosetto2016psi}. These approaches are complementary: local sensing measures operational response, while EO observes the surrounding mechanisms that can explain or anticipate that response.

Digital twins have also been proposed as run-time predictive models for resilient CPS~\cite{flammini2021dtruntime,ge2025simulation,ge2025traffic} and as containers for anomaly detection in the Industrial IoT~\cite{debenedictis2023dtad}. The IoT-edge-cloud continuum provides the distributed computing substrate required to place latency-sensitive processing near sensors while retaining cloud-scale analytics~\cite{oikawa2022line, gkonis2023continuum,oikawa2023dynamic}. Multi-level fusion can improve anomaly detection while preserving modularity and explanations~\cite{guarino2024twolevel,faramondi2023hybrid}, and self-adaptation can trade sensing resources against safety integrity~\cite{flammini2020adaptation}. The MAPE-K pattern remains a well-established basis for such self-management~\cite{kephart2003autonomic}.

Few studies jointly address the space-ground data fabric, hierarchical railway twins, quality-aware probabilistic fusion, adaptive edge-cloud operation, and safety-oriented evidence presentation. This work addresses the gap through four coupled pillars: hierarchical AIoT architecture, interpretable quality-aware fusion, safety-constrained adaptation, and controlled multi-baseline evaluation. Their co-design around shared twin state, quality, and provenance distinguishes the approach from pipelines that treat sensing, inference, adaptation, and assurance independently.

\section{System Model and Requirements}
The railway corridor is partitioned into semantically stable segments $s\in\mathcal S$, linked to tracks, structures, slopes, drainage areas, and maintenance identifiers. A stream $m$ produces observations $\vect y^{m}_{s,t}$ with event time $t$, location support, quality $q^{m}_{s,t}\in[0,1]$, and provenance $\nu^{m}_{s,t}$. The four source families in Table~\ref{tab:sources} exhibit different AIoT constraints.

\begin{table}[t]
\caption{Evidence Sources and AIoT Implications}
\label{tab:sources}
\centering
\scriptsize
\setlength{\tabcolsep}{3.1pt}
\begin{tabularx}{\columnwidth}{>{\raggedright\arraybackslash}p{1.15cm}YY}
\toprule
\textbf{Source} & \textbf{Safety evidence} & \textbf{AIoT challenge and treatment} \\
\midrule
Mobile/ local & Track response, vibration, acceleration, geometry proxies, odometry & High rate and low latency; edge feature extraction, device-health monitoring, burst buffering, map matching \\
Trackside/ environment & Rainfall, water level, local displacement, temperature & Sparse deployment and mixed protocols; semantic asset IDs, quality metadata, event-time alignment \\
Satellite/ remote & Ground motion, moisture/water, vegetation, terrain and hazard context & Multi-day revisit, clouds/coherence and broad spatial support; geospatial catalogues, freshness decay, targeted processing \\
Enterprise & Asset topology, inspections, work orders, faults and interventions & Episodic and heterogeneous labels; provenance graph, ontology mapping, feedback to the twin \\
\bottomrule
\end{tabularx}
\end{table}

The architecture is driven by seven requirements: (R1) common spatio-temporal referencing; (R2) explicit quality, staleness, and provenance; (R3) local operation under intermittent connectivity; (R4) scalable fusion across corridor segments; (R5) adaptive use of sensing, network, and compute resources; (R6) interpretable and calibrated outputs for human review; and (R7) interoperability with geospatial and maintenance systems. Trustworthiness is treated as a system property spanning data, models, interfaces, and organisational controls, consistent with the risk-based principles of the NIST AI RMF~\cite{nist2023airmf}.

For each segment, a hierarchical twin state is defined as
\begin{equation}
\mathcal T_s(t)=\langle A_s,\vect z_s(t),\vect q_s(t),\vect p_s(t),\mathcal K_s,\vect a_s(t)\rangle,
\label{eq:twin}
\end{equation}
where $A_s$ is the asset/topology model, $\vect z_s$ contains observed and edge-derived features, $\vect q_s$ contains quality and provenance, $\vect p_s$ is the probabilistic condition state, $\mathcal K_s$ is the knowledge base, and $\vect a_s$ is the active sensing and decision policy. Device twins maintain source health; segment twins maintain short-term local state; the corridor twin integrates cross-source and cross-segment evidence.

\subsection{Event-Time Association and Twin Consistency}
Mobile observations, EO pixels, and maintenance events cannot be joined by timestamp equality. An association operator maps each observation to a segment and an analysis instant while accounting for spatial overlap, quality, and age. For source $m$, a segment-level feature is
\begin{equation}
 \bar e^m_{s,t}=\frac{\sum_{k\in\mathcal W_t}\omega^m_{s,t,k}e^m_k}
 {\sum_{k\in\mathcal W_t}\omega^m_{s,t,k}},\quad
 \omega^m_{s,t,k}=o_{s,k}q^m_k\exp\!\left(-\frac{t-t_k}{\tau_m}\right),
\label{eq:association}
\end{equation}
where $o_{s,k}$ is the spatial overlap between the observation footprint and segment $s$, $\tau_m$ is a source-specific freshness constant, and $\mathcal W_t$ is an event-time window. For a train-borne source, $o_{s,k}$ depends on map-matching confidence and odometry/GNSS consistency; for EO, it depends on pixel or persistent-scatterer support relative to the corridor and its surrounding hazard zone.

Quality is retained as first-class twin state rather than collapsed into the feature value. A conservative decomposition is
\begin{equation}
 q^m_{s,t}=q_{\rm health}^m q_{\rm geo}^m q_{\rm time}^m q_{\rm proc}^m,
\label{eq:qualityproduct}
\end{equation}
covering device health, spatial registration, freshness, and processing validity. Late-arriving data are applied through versioned event replay: the corridor twin records the previous posterior, the new evidence, and the revised posterior instead of silently overwriting history. Contradictory sources are preserved because contradiction may indicate a local defect, an environmental precursor not yet manifested in track response, or a sensor/positioning fault. This event-sourced design supports reproducibility and post-event audit.

\section{Adaptive AIoT Digital-Twin Architecture}
\begin{figure*}[t]
\centering
\includegraphics[width=0.99\textwidth]{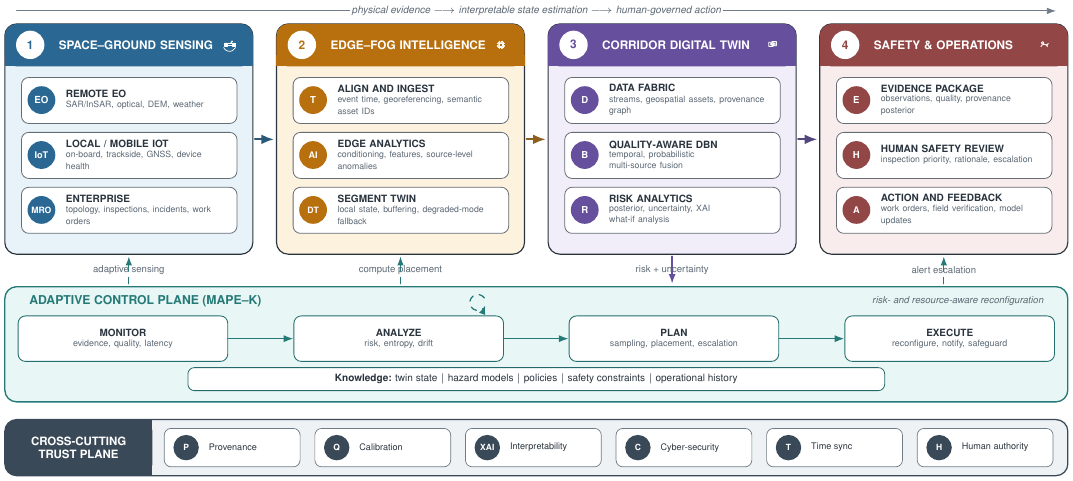}
\caption{Hierarchical AIoT digital-twin architecture with four separated evidence-to-action stages. The MAPE-K control plane adapts sensing, compute placement, and alert escalation; the trust plane provides provenance, calibration, interpretability, cyber-security, time synchronisation, and human authority.}
\label{fig:architecture}
\end{figure*}

Figure~\ref{fig:architecture} shows the proposed architecture. The physical CPS combines space-based, mobile, trackside, and enterprise evidence. Edge nodes perform time synchronisation, georeferencing, signal conditioning, feature extraction, and source-specific anomaly detection. A short-lived device/segment twin shard supports buffering and degraded operation when cloud connectivity is unavailable. The cloud data fabric integrates stream and geospatial assets, while the corridor twin maintains topology, historical state, probabilistic dependencies, and planned actions.

\subsection{Edge-Cloud Partitioning}
Raw high-frequency signals are not continuously transmitted. Instead, the edge computes quality indicators, compact features, and source-level anomaly scores. Raw windows are retained locally and uploaded selectively when uncertainty, drift, or hazard risk increases. The cloud performs cross-source temporal reasoning, long-horizon state estimation, what-if analysis, and corridor-level prioritisation. This division limits uplink and latency without discarding the possibility of forensic re-analysis.

The placement of a function $f$ is not fixed. A feature extractor may run on the vehicle or trackside gateway, a segment-level filter may run at the edge, and a corridor DBN may run in the cloud. During connectivity loss, the segment twin uses a safe fallback policy; after reconnection, event-time replay reconciles local and corridor states. The twin therefore represents both the physical asset and the computational configuration used to observe it.

\subsection{Interoperability and Trust Plane}
Open interfaces reduce coupling between EO providers, IoT devices, and railway systems. OGC SensorThings can represent heterogeneous observations and metadata, while STAC can catalogue EO and other spatio-temporal assets~\cite{ogc2021sensorthings,ogc2025stac}. A stable corridor-segment identifier connects these interfaces to the railway asset hierarchy. The evidence record stores timestamps, processing versions, model identifiers, quality flags, and lineage so that an alert can be reconstructed.

Cyber-security, time integrity, access control, and model provenance are cross-cutting concerns rather than a separate post-processing step. A compromised or drifting source must reduce confidence instead of silently contaminating the fused state. Likewise, an explanation must distinguish evidence supporting a hazard hypothesis from missing or contradictory evidence. These mechanisms are necessary before AI output can be considered within a railway RAMS process~\cite{iec62278}.

\section{Trustworthy Two-Level Information Fusion}
\subsection{Edge Evidence and Quality Variables}
For each source $m$, an edge model $g_m$ transforms raw observations into a compact evidence vector
\begin{equation}
\vect e^m_{s,t}=g_m\!\left(\vect y^m_{s,t};\theta_m\right), \qquad
q^m_{s,t}=h_m\!\left(\vect y^m_{s,t},\nu^m_{s,t}\right).
\end{equation}
The model may be a signal-processing rule, a nominal-behaviour model, or an unsupervised anomaly detector~\cite{ruff2021anomaly}. Quality $q^m_{s,t}$ aggregates sensor health, geolocation uncertainty, coherence/cloud information, freshness, missingness, and preprocessing diagnostics. This first fusion level intentionally remains source specific so that domain features and failure modes are preserved.

\subsection{Quality-Aware Dynamic Bayesian Network}
The second level is an interpretable DBN~\cite{murphy2002dbn}. Let $X_{s,t}$ be the latent segment state, with states for nominal condition, precursor and critical ground movement, flooding/subgrade instability, and track degradation. Given evidence $\vect e_{s,t}$, quality $\vect q_{s,t}$, and the previous action $\vect a_{s,t-1}$, filtering is
\begin{align}
 \bar p_t(x) &= \sum_{x'}p(x\mid x',\vect a_{t-1})p_{t-1}(x'), \nonumber\\
 p_t(x) &\propto p(\vect e_t\mid x,\vect q_t)\,\bar p_t(x),
\label{eq:dbn}
\end{align}
For continuous evidence, a simple quality-dependent emission is
\begin{equation}
 p(e^m_t\mid X_t=x,q^m_t)=\mathcal N\!\left(\mu_{m,x},\frac{\Sigma_{m,x}}{\max(q^m_t,\epsilon)}\right),
\label{eq:quality}
\end{equation}
which broadens the likelihood of stale or unreliable evidence instead of treating it as equally informative. More expressive conditional distributions can be substituted without changing the architecture.

\begin{figure}[!t]
\centering
\includegraphics[width=0.9\columnwidth]{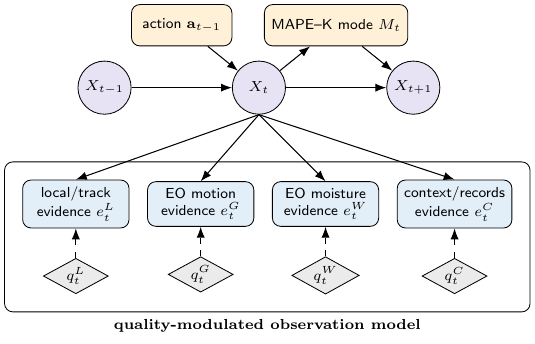}
\caption{Quality-modulated DBN fragment. The latent state evolves under the previous action; source evidence is conditionally related to the state, while quality variables modulate its reliability. The inferred state drives the next MAPE-K mode.}
\label{fig:dbn}
\end{figure}
The hazard score and posterior entropy are
\begin{equation}
 R_{s,t}=\sum_x c_x p(X_{s,t}=x\mid\cdot), \qquad
 H_{s,t}=-\sum_x p_x\log p_x,
\label{eq:riskentropy}
\end{equation}
where $c_x$ is a severity-dependent cost. Interpretability is supported at three levels: posterior state probabilities, transition paths, and source contributions. A source contribution can be exposed as a log-likelihood ratio
\begin{equation}
 \Delta^m_{s,t}=\log\frac{p(e^m_{s,t}\mid X_{s,t}\in\mathcal H,q^m_{s,t})}
 {p(e^m_{s,t}\mid X_{s,t}=N,q^m_{s,t})},
\end{equation}
where $\mathcal H$ is the set of hazard states. The resulting evidence record separates observation, model inference, uncertainty, and recommended action; this is preferable to presenting a single opaque score~\cite{doshi2017interpretability}.

\section{MAPE-K Self-Adaptation}
The MAPE-K controller monitors posterior risk, entropy, source health, communication state, and latency; analyses whether the current configuration is adequate; plans a new sensing and placement policy; and executes it under stored safety constraints. The action vector is
\begin{equation}
\vect a_t=\langle\rho_t,\gamma_t,\kappa_t,\eta_t\rangle,
\end{equation}
where $\rho_t$ is sensing rate, $\gamma_t$ is uplink granularity, $\kappa_t$ is edge/cloud placement, and $\eta_t$ is alert/escalation level.

The general policy can be expressed as a constrained optimisation:
\begin{align}
 \min_{\pi}\;\E_{\pi}\!\sum_t &\left[\lambda_c C_{\rm comm}(\vect a_t)+\lambda_l C_{\rm lat}(\vect a_t)+\lambda_r C_{\rm risk}(X_t,\hat X_t)\right] \nonumber\\
 \text{s.t. }&\Pr_{\pi}(\text{miss}\mid X_t\in\mathcal C)\leq\varepsilon,\quad L_t\leq L_{\max},
\label{eq:policy}
\end{align}
where $\mathcal C$ contains critical states. The controlled evaluation uses a transparent three-mode threshold policy rather than learning $\pi$, as summarised in Table~\ref{tab:modes}. This makes the adaptation logic inspectable and supports later verification.

\begin{table}[t]
\caption{MAPE-K Operating Modes Used in the Evaluation}
\label{tab:modes}
\centering
\scriptsize
\setlength{\tabcolsep}{3pt}
\begin{tabularx}{\columnwidth}{p{0.85cm}YY}
\toprule
\textbf{Mode} & \textbf{Sensing/compute configuration} & \textbf{Transition rationale} \\
\midrule
Nominal & Low-rate summaries; edge inference; scheduled cloud fusion & Low risk and entropy; healthy sources \\
Watch & Higher local rate; selected raw windows; refreshed corridor inference & Elevated risk/entropy, stale EO, or source degradation \\
Critical & High-rate evidence; redundant inference; immediate human escalation & High hazard or critical-state posterior \\
\bottomrule
\end{tabularx}
\end{table}

Hysteresis, minimum dwell times, safe minimum sampling, and human confirmation are required in deployment to prevent oscillation and unsafe resource reduction. The controller may recommend targeted EO processing, an inspection type, or a raw-data upload; it must not autonomously authorise train movement or maintenance release.

\section{Controlled Evaluation}
\subsection{Research Questions and Benchmark}
Synchronous labelled field data spanning local measurements, EO, source health, and verified maintenance outcomes are not yet available at sufficient scale. The architecture is therefore evaluated using a controlled generative benchmark. This is a test of methodological properties, not a claim of operational performance. The benchmark addresses three research questions: \emph{RQ1}, does quality-aware fusion improve discrimination and calibration over single-source and static fusion? \emph{RQ2}, can adaptation approach always-high-rate inference with lower communication load? \emph{RQ3}, does the method retain useful precursor-to-critical episode recall and lead time?

Each Monte Carlo run simulates 60 corridor segments over 220 days. A segment has a 0.42 probability of one ground-motion, flooding, or track-degradation episode. Each episode includes a 12--25 day precursor and a 12--31 day critical interval. These are benchmark design parameters chosen to provide enough positive cases, long nominal intervals, and multiple sensing opportunities before critical onset; they are not estimates of field incidence or universal precursor duration. Local evidence is available daily in nominal and high-rate variants. Ground-motion EO is acquired every six days with 10\% missing acquisitions; moisture/water EO is acquired every five days with 22\% missingness. EO quality decays with age. In 28\% of segments, the nominal local stream contains a short drift interval that is reflected in device-health quality. Gaussian emissions are used so that the effect of quality-aware variance inflation is directly inspectable.

For each run, 30 segments calibrate decision thresholds to a 2\% false-positive rate on nominal samples, and 30 independent segments are used for testing. Results are aggregated over 20 seeds and reported with bootstrap 95\% confidence intervals. The complete generator, configuration, and evaluation script are included in the accompanying package.

\subsection{Baselines and Metrics}
Six methods are compared: (i) local-only scoring; (ii) EO-only scoring; (iii) static equal-weight late fusion; (iv) a quality-aware DBN using nominal-rate local evidence; (v) an always-high-rate DBN; and (vi) the adaptive twin/DBN. Metrics are AUROC, area under the precision-recall curve (AUPRC), Brier score, F1, false alarms per 1000 nominal days, episode recall by critical onset, and median lead from the first episode-consistent alert to critical onset. AUPRC is emphasised because hazard days are the minority class.

In the evaluated policy, the critical mode is selected when the critical posterior is at least 0.42 or total hazard posterior is at least 0.78. Watch mode is selected when hazard posterior is at least 0.18, posterior entropy is at least 1.25, or EO quality is below 0.12; otherwise nominal mode is used. Relative uplink units are 1, 3, and 8 for nominal, watch, and critical modes.

\section{Results and Discussion}
\begin{figure*}[t]
\centering
\includegraphics[width=0.9\textwidth]{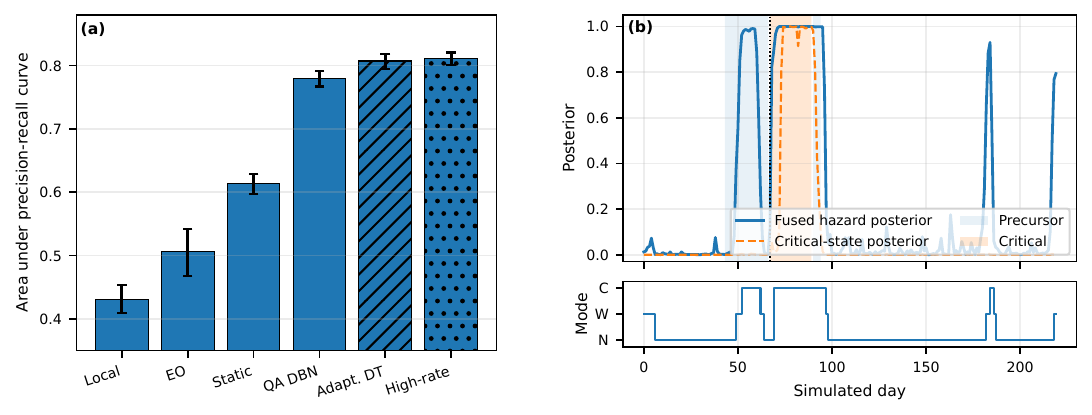}
\caption{Controlled evaluation. (a) Mean AUPRC with bootstrap 95\% confidence intervals over 20 runs. (b) Representative fused posterior and MAPE-K mode sequence; N, W, and C denote nominal, watch, and critical modes. Shading marks the simulated precursor and critical intervals.}
\label{fig:evaluation}
\end{figure*}

Figure~\ref{fig:evaluation}(a) shows that both DBN variants substantially outperform static fusion and single-source baselines in AUPRC. Figure~\ref{fig:evaluation}(b) illustrates a representative ground-motion episode: the hazard posterior rises during the precursor interval, the critical posterior rises at the simulated transition, and the controller moves from nominal to watch/critical operation. The mode returns to nominal after the posterior decays, demonstrating closed-loop resource adaptation rather than a permanently high-rate configuration.

Table~\ref{tab:results} reports the main results. Adaptive fusion improves AUPRC by 31.6\% and F1 by 29.7\% relative to static fusion, while reducing Brier score by 51.3\%. It reaches 0.807 AUPRC, only 0.4\% below the always-high-rate DBN. Mean uplink use is 1.97 units compared with 8 units for always-high operation, a reduction of 75.4\% (95\% CI: 74.9--76.0\%). The controller spends 78.2\% of time in nominal mode, 11.2\% in watch, and 10.6\% in critical.

\begin{table}[t]
\caption{Controlled Test Results, Mean [95\% CI]}
\label{tab:results}
\centering
\scriptsize
\setlength{\tabcolsep}{2.2pt}
\begin{tabular}{lccccc}
\toprule
\textbf{Method} & \textbf{AUPRC}$\uparrow$ & \textbf{Brier}$\downarrow$ & \textbf{F1}$\uparrow$ & \textbf{Recall}$\uparrow$ & \textbf{Lead [d]}$\uparrow$ \\
\midrule
Local only & .431 [.409,.453] & .150 & .412 & .837 & 8.6 \\
EO only & .506 [.468,.542] & .148 & .474 & .646 & 13.0 \\
Static fusion & .614 [.597,.629] & .130 & .566 & .945 & 12.0 \\
Quality-aware DBN & .780 [.767,.791] & .068 & .711 & .921 & 10.2 \\
Adaptive twin/DBN & \textbf{.807} [.795,.818] & .064 & .734 & .934 & 10.3 \\
Always-high DBN & .811 [.801,.821] & \textbf{.057} & \textbf{.736} & .940 & 9.9 \\
\bottomrule
\end{tabular}
\end{table}

The results reveal a trade-off that would be hidden by a single metric. EO-only and static fusion show longer median lead because environmental evidence appears early, but EO-only misses more episodes and static fusion has much poorer precision and calibration. The adaptive DBN sacrifices a small amount of nominal lead in exchange for a substantially better balance of precision, recall, and confidence. Its episode recall is 93.4\%, with a median 10.3-day lead under the simulated assumptions. False alarms remain close to the calibrated target (22.4 per 1000 nominal segment-days).

Quality-aware inference is important when EO becomes stale or a local source drifts. Static fusion cannot distinguish a weak but reliable indicator from a strong low-quality one. Equation~\eqref{eq:quality} reduces the influence of low-quality evidence while preserving it for explanation. Adaptation then acquires higher-quality local evidence only when the posterior or uncertainty justifies the cost. The controlled results support the architectural hypothesis that a digital twin should manage both condition state and observation configuration.

\subsection{Robustness to Remote-Sensing Quality Degradation}
\begin{figure}[t]
\centering
\includegraphics[width=0.9\columnwidth]{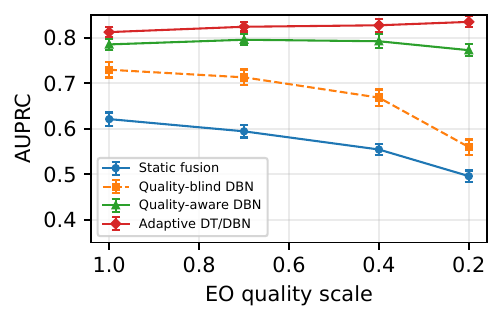}
\caption{Robustness to degraded EO quality. Error bars are 95\% confidence intervals over 12 controlled runs. The horizontal axis progresses from nominal quality ($\alpha=1$) toward severe degradation ($\alpha=0.2$).}
\label{fig:qualitystress}
\end{figure}

A separate stress experiment evaluates graceful degradation when remote observations become less reliable. EO quality metadata are multiplied by a scale $\alpha\in\{1.0,0.7,0.4,0.2\}$ and additional zero-mean noise is injected with standard deviation proportional to $\sqrt{1/\alpha-1}$. The latent hazard process and local observations are left unchanged. Results in Fig.~\ref{fig:qualitystress} aggregate 12 independent runs and therefore isolate the response of the fusion and adaptation mechanisms to degraded remote evidence.

Static fusion decreases from 0.621 to 0.496 AUPRC, and a quality-blind DBN decreases from 0.730 to 0.560. In contrast, quality-aware inference remains nearly stable (0.785 to 0.773). The adaptive twin remains between 0.812 and 0.835 because low EO quality triggers watch operation and substitutes higher-rate local evidence for unreliable remote evidence. This should not be read as a benefit of poorer EO; it is a fail-operational response obtained at increased sensing and communication effort. The experiment also shows that quality metadata must be calibrated and protected: optimistic or manipulated quality values could prevent the intended reconfiguration and are therefore part of the safety and cyber-security boundary.

\section{Safety, Trustworthiness, and Operational Implications}
\subsection{Expected Safety Contribution}
The architecture can support safety improvement through four mechanisms. First, environmental precursors can be related to the measured response of the railway asset, providing more informative inspection triggers than either source alone. Second, source health and uncertainty are propagated into the posterior, reducing the risk that stale EO or sensor drift is mistaken for confident evidence. Third, the evidence record exposes alternative hypotheses and source contributions to a human reviewer. Fourth, the MAPE-K loop raises sensing and communication effort when risk or uncertainty increases, while retaining a safe minimum configuration.

These mechanisms do not establish a safety claim by themselves. A deployment would require hazard analysis, independent verification of the monitoring chain, calibration against representative corridors and seasons, defined human responsibilities, and integration into the applicable RAMS lifecycle~\cite{iec62278}. Safety benefit should be measured using missed-event probability, alert timeliness, inspection yield, and the effect on exposure to emergency interventions. The system should remain advisory until its performance and failure behaviour are supported by operational evidence.

\begin{table*}[t]
\caption{Examples of Interpretable Evidence Patterns and Safety-Oriented Follow-Up}
\label{tab:evidencepatterns}
\centering
\scriptsize
\setlength{\tabcolsep}{4pt}
\begin{tabularx}{\textwidth}{>{\raggedright\arraybackslash}p{2.35cm}YYY}
\toprule
\textbf{Condition hypothesis} & \textbf{Local/mobile evidence} & \textbf{Remote/context evidence} & \textbf{Interpretation and recommended follow-up} \\
\midrule
Slope movement or subsidence & Persistent change in dynamic response or geometry proxy at a stable location & Accelerating InSAR/ground-motion trend; susceptible terrain unit & Corroborated environmental mechanism; inspect both track geometry and slope/structure, with elevated priority \\
Flooding or subgrade instability & Response change during/after wet periods; possible recovery or progressive settlement & Surface-water/moisture anomaly, rainfall accumulation, drainage context & Inspect drainage, formation and ballast; distinguish temporary wet response from persistent degradation \\
Progressive track degradation & Recurrent local trend across passages, with consistent positioning & No material EO change or only weak environmental support & Prefer track/ballast hypothesis; schedule geometry or structure inspection rather than slope intervention \\
Vegetation or debris exposure & Limited local manifestation until clearance or impact becomes operationally relevant & Optical change, vegetation index trend, terrain/line-side context & Target line-side inspection or clearance; maintain lower confidence if optical evidence is stale or cloud affected \\
Sensor or positioning fault & Isolated abrupt deviation, poor device-health or inconsistent odometry/GNSS & No corroborating environmental change; adjacent segments remain nominal & Verify sensor, calibration and map matching before escalating an infrastructure alarm \\
\bottomrule
\end{tabularx}
\end{table*}

\subsection{Interpretability and Human Oversight}
A trustworthy alert is represented as an evidence bundle rather than a binary alarm. It identifies the segment, temporal window, supporting and contradicting sources, source quality, posterior state, uncertainty, transition history, and recommended inspection type. Examples include track-geometry inspection, drainage assessment, slope survey, vegetation clearance, or sensor verification. This separation between evidence, inference, and action supports falsifiability and audit: an engineer can determine whether a conclusion follows from local response, environmental context, or both.

Human oversight is retained at two points. Operators approve escalation from model output to operational inspection, and verified outcomes are returned to the knowledge base. This feedback supports recalibration, active refinement of anomaly models, and monitoring for distribution shift. Explainability is therefore not limited to a post-hoc plot; it is embedded in the twin's state, provenance, and workflow.

\subsection{Resource and Cost Implications}
The 75.4\% simulated uplink reduction illustrates a systems-level benefit of adaptation, but it should not be interpreted as a field cost estimate. In operation, communication and cloud savings depend on sampling rates, vehicle connectivity, compression, corridor length, and EO procurement. More important operational savings may arise from fewer unnecessary field visits, better selection of inspection type, more efficient track possessions, and earlier planned intervention instead of emergency work. Such savings remain secondary to demonstrating that the monitoring process improves decision quality without introducing unacceptable safety or cyber-security risk.

\section{Run-Time Assurance and Safe Degradation}
MAPE-K optimises the monitoring configuration, but adaptation alone does not provide an assurance argument. A small, independently testable assurance kernel is therefore placed between the adaptive planner and the executed configuration. Inspired by the Simplex principle~\cite{seto1998simplex}, it can veto resource reductions, quarantine a source, or force conservative escalation without depending on the internal implementation of the anomaly detectors or DBN. In this advisory application the fallback does not control train movement; it preserves evidence-handling invariants and prevents an uncertain analytical path from suppressing inspection-relevant information.

Let modes be ordered as nominal $< $ watch $< $ critical. The executed mode and minimum sensing rate are
\begin{equation}
 m_t^{\rm exe}=\max\{m_t^{\rm MAPE-K},\phi(\vect r_t)\},\qquad
 \rho_t^{\rm exe}\geq \rho_{\min}(m_t^{\rm exe}),
\label{eq:assurance}
\end{equation}
where $\vect r_t$ contains time-integrity status, connectivity, minimum source quality, model-drift indicators, posterior risk, and entropy. The deterministic guard $\phi$ raises the minimum mode whenever a precondition of trustworthy fusion is violated. An override is stored with the triggering evidence, active model/configuration versions, and restoration condition. This makes degraded operation observable and testable rather than an undocumented side effect of missing data.

\renewcommand{\arraystretch}{0.94}
\begin{table*}[t]
\caption{Run-Time Assurance Conditions and Conservative Responses}
\label{tab:rta}
\centering
\scriptsize
\setlength{\tabcolsep}{4pt}
\begin{tabularx}{\textwidth}{>{\raggedright\arraybackslash}p{2.35cm}YYY}
\toprule
\textbf{Condition} & \textbf{Detection evidence} & \textbf{Assurance response} & \textbf{Recorded rationale / restoration condition} \\
\midrule
Stale or low-quality EO & Acquisition age, coherence/cloud flag, georegistration and processing validity & Broaden or suppress the affected likelihood; enter at least watch mode; increase local evidence acquisition where available & Quality factors, excluded products, substituted sources; restore after validated fresh acquisition \\
Local sensor drift or failure & Device-health residual, calibration check, discontinuity, cross-source inconsistency & Quarantine the stream; retain raw buffer; use redundant/local-context or remote evidence; request sensor verification & Health trajectory, conflict pattern, affected time/segment; restore after calibration or replacement evidence \\
Connectivity or cloud outage & Heartbeat loss, queue age, round-trip latency, service-health monitor & Continue segment-twin inference at the edge; enforce safe minimum sampling; buffer evidence; forbid automatic downshift & Last consistent cloud state, buffered interval, local policy version; reconcile by event-time replay \\
Clock, GNSS, or map-matching anomaly & Non-monotonic time, odometry/GNSS disagreement, low spatial-association confidence & Block cross-source association for affected samples; preserve them as integrity events; avoid confident fused escalation & Failed integrity checks and alternative position hypotheses; restore after trusted re-synchronisation \\
Model or calibration shift & Out-of-distribution score, posterior calibration residual, population-stability indicator & Freeze online update; use conservative priors/thresholds or a validated baseline; require human review for high-impact alerts & Drift evidence, reference data and model version; restore after offline validation and controlled release \\
Conflicting high-severity evidence & Large source log-likelihood contributions with incompatible hazard hypotheses & Maintain watch/critical collection; show competing explanations; route to domain expert rather than averaging away conflict & Source contributions, uncertainty and requested inspection type; close after inspection or additional evidence \\
\bottomrule
\end{tabularx}
\end{table*}
\renewcommand{\arraystretch}{1}

\subsection{Computational and Timing Implications}
For a segment and analysis instant, event-time association in~\eqref{eq:association} is linear in the observations retained in the source windows. DBN filtering is $O(|\mathcal X|^2+M|\mathcal X|)$ per step for $|\mathcal X|$ latent states and $M$ conditionally independent evidence channels; segment updates are parallelisable. Edge complexity remains model dependent, but only compact evidence and selected raw windows need to traverse the network. A deployment can monitor the technical latency budget $L=L_{\rm sense}+L_{\rm edge}+L_{\rm net}+L_{\rm fusion}$ and compare it with the maximum age allowed for each advisory class. Human decision time is reported separately because it belongs to the operational process rather than the automated inference path. The present study does not claim measured real-time performance; these bounds identify what must be instrumented during shadow-mode and corridor pilots.

\section{Limitations and Field-Validation Roadmap}
The evaluation deliberately isolates architectural effects and has several limitations. Emission distributions and transition probabilities are synthetic; spatial dependence among adjacent segments is not modelled; the DBN conditional-independence structure is simplified; EO availability is represented by fixed revisit and missingness processes; and latency, cyber-attacks, and model-update failures are not yet simulated. The numerical values therefore cannot be transferred to an operational railway.

Field validation should proceed in four stages. First, retrospective studies should align verified events, maintenance records, local measurements, and EO products to estimate observation models and quality functions. Second, shadow-mode deployment should compare alerts with existing inspections without affecting operations. Third, prospective corridor pilots should evaluate seasonal and geographic transfer, calibration, human factors, and communication load. Fourth, safety-case integration should define performance envelopes, degraded modes, configuration control, and monitoring of residual risk. Spatial DBNs or factor graphs can subsequently model dependencies between neighbouring segments, while what-if simulations can evaluate whether an environmental precursor is consistent with the predicted local response.

\subsection{Protocol for Operational Evidence}
A field study should pre-register the segment/event taxonomy, prediction horizon, censoring rules, and inspection ground truth. Random sample splitting would be inadequate because adjacent segments and repeated passages create spatial and temporal leakage. Evaluation should therefore combine blocked temporal validation, leave-one-corridor-out transfer, and seasonal stress tests. Probability quality should be reported through Brier score and calibration error in addition to discrimination; safety-oriented measures should include event recall by critical onset, lead-time distributions, false alarms per 1000 segment-days, and missed-event severity.

The usefulness of fusion must also be evaluated at the decision level. Relevant measures include inspection yield, correctness of the recommended inspection type, time required to interpret an evidence bundle, and the proportion of alerts for which an engineer can identify supporting and contradicting sources. AIoT performance should be reported as bytes per corridor-kilometre/day, edge processing time, cloud-fusion latency, buffered evidence during outages, and mode occupancy. Results should be stratified by hazard type, source availability, geography, and quality range rather than reduced to a single average. Dataset/model cards, versioned configuration records, and replayable alert packages would then provide traceable evidence for the safety case. The controlled results in this paper are intended to formulate these hypotheses and support test sizing, not to replace such operational validation.

\section{Conclusion}
This paper introduced an adaptive trustworthy AIoT digital-twin architecture combining hierarchical twins, edge anomaly detection, quality-aware DBN fusion, an auditable evidence record, and MAPE-K control of sensing, communication, and computation. Controlled results show that adaptive fusion can approach always-high-rate predictive performance while substantially reducing uplink use and improving discrimination and calibration over static or single-source alternatives. These results are not field claims; they provide a reproducible baseline and identify the mechanisms requiring operational validation. Subject to the staged field-validation process outlined above, the architecture offers a concrete foundation for next-generation climate-resilient, interpretable, and human-governed systems to improve railway safety through pro-active monitoring and predictive maintenance.

\section*{Acknowledgment and Disclaimer}
The work of Francesco Flammini was supported by SERI under contracts 23.00321 and 24.00528, associated with Horizon Europe grant agreements 101121842 and 101175856 (Academics4Rail and PhDs EU-Rail research projects). The work of Hangli Ge was supported by a research grant from the Telecommunications Advancement Foundation (TAF), Japan. However, the views expressed in this paper are solely of the authors and do not necessarily reflect those of the funding agencies, which can not be held accountable for those.

\bibliographystyle{IEEEtran}
\bibliography{references}

\end{document}